\documentclass[10pt,journal,twocolumn]{IEEEtran}
\usepackage{cite,array}
\usepackage{amsmath,amssymb,amsfonts}
\usepackage{algorithmic}
\usepackage{textcomp}
\usepackage[table]{xcolor}
\usepackage{makecell}
\usepackage{psfrag}
\usepackage{arydshln}
\usepackage{url}
\usepackage{soul}
\usepackage{tabularx}
\usepackage{comment}
\usepackage{graphicx,color}
\usepackage{epstopdf}
\usepackage[nolist]{acronym}
\usepackage{multirow}
\usepackage{longtable}
\usepackage{adjustbox}

\usepackage{etoolbox}
\usepackage{wrapfig}
\usepackage{epsfig}
\usepackage{color}
\usepackage{amsmath}
\usepackage{amssymb}
\usepackage{amsthm}
\newtheorem{theorem}{Theorem}[]
\newtheorem{lemma}[]{Lemma}

\usepackage{mathabx}
\usepackage{enumerate}
\usepackage{multirow}
\usepackage{bbm}
\usepackage{algorithm}
\usepackage{algorithmic}
\usepackage{lipsum,amsmath,multicol}
\usepackage{stfloats}
\usepackage{arydshln} 
\usepackage{amsfonts}
\usepackage{dsfont}
\usepackage{upgreek}
\usepackage{tikz}
\usepackage{pgfplots}
\usepackage{pgfplotstable}
\pgfplotsset{compat=newest}
 \usetikzlibrary{plotmarks}
  \usetikzlibrary{arrows.meta}
  \usepgfplotslibrary{patchplots}
   \usepackage{subcaption}
\usepackage{verbatim}
\usepackage{booktabs} % Top and bottom rules for tables
\usepackage{stfloats}
 
\usepackage[capitalise]{cleveref}
\Crefname{equation}{Eq.\!}{Eqs.\!}
\Crefname{figure}{Fig.\!}{Figs.\!}
\Crefname{tabular}{Tab.\!}{Tabs.\!}
\Crefname{section}{Section\!}{Sections.\!}

\definecolor{Linen}{rgb}{0.9803,0.9411,0.9019}
\definecolor{White}{rgb}{1,1,1}
\definecolor{Lightred}{rgb}{1,0.3803,0.3803}
\definecolor{Coral}{rgb}{1,0.4980,0.3137}
\definecolor{Grayblue}{rgb}{0.9411,0.9411,0.9803}
\definecolor{DarkLinen}{rgb}{0.729,0.7176,0.635}
\begin{document}
\bstctlcite{IEEEexample:BSTcontrol}
\title{Asymptotic Performance Analysis of the $k$-th Best Fluid Antenna Selection over Independent and Non-Identically Distributed Fading Channels }
	\author{ Srinivas Sagar  and  Sheetal Kalyani \\
      \thanks{\hspace{-0.7cm} \\
Srinivas Sagar and Sheetal Kalyani are with the Dept. of Electrical Engg., IIT Madras, India. Emails: \{ee21d051@smail, 
skalyani@ee\}.iitm.ac.in.}}

	\maketitle

\begin{abstract}
In this paper, we consider Gumbel and Generalized Extreme Value distributions to characterize the Fluid Antenna Systems channel and derive the asymptotic distribution of the normalized $k$-th largest order statistic for a sequence of independent but non-identically distributed (i.n.i.d.) random variables with distinct distribution parameters. Using extreme value theory (EVT), we obtain closed-form expressions for the normalizing constants and the limiting cumulative distribution function (CDF). Furthermore, we derive expressions for the outage probability and average throughput. Finally, we validate the theoretical results through Monte Carlo simulations, demonstrating their accuracy.

\end{abstract}

\section{Introduction}
Fluid Antenna Systems (FAS) allow antennas to reconfigure their position within a small region, enhancing signal quality and diversity for next‑generation wireless networks \cite{new2024tutorial,xu2026performance}. In a single FAS point‑to‑point system, the receiver selects the antenna port with the strongest instantaneous channel, thereby mitigating fading and improving reliability. Modeling the channels in these systems is crucial, but recent studies show that it is still difficult to get simple performance formulas for FAS. Deriving the FAS channel distribution has involved complex methods such as multi‑fold integrals \cite{khammassi2023new}, copula theory \cite{ghadi2023copula}, and spatial correlation \cite{wong2020fluid}. Since these methods result in complicated formulas, the authors of \cite{xu2026performance} applied extreme value theory (EVT) to model the FAS channel distribution and obtained much simpler, more manageable expressions. The FAS channel distribution was modeled using both the Gumbel distribution and the more general Generalized Extreme Value (GEV) distribution.

FAS has also been used in Multiple‑Input Multiple‑Output (MIMO) systems, where both the transmitter and receiver have fluid antennas. This setup lets each side change its antenna position, giving the system more flexibility. With this added diversity, FAS‑based MIMO can achieve stronger signals and more reliable connections than traditional fixed‑antenna systems. Authors of \cite{han2025cell} consider a cell‑free network where users connect to their nearest base stations (BSs). Each BS uses multiple fixed antennas to serve its users, while each user relies on a FAS for reception. In \cite{liao2025joint}, the authors study FA‑assisted Multi User MIMO networks and focus on jointly optimizing the beamforming matrices and antenna positions to maximize the weighted sum rate (WSR). When several FAS are available, it is important to choose the best one for communication. To understand system performance, we can study how the distribution of the best FAS behaves as the number of antennas grows. EVT is useful here because it helps describe not only the best antenna but also the $k$‑th best choice. 
% This motivates research into using EVT for analyzing and improving FAS‑based systems.

Various studies in communications have used EVT to describe the limiting distribution of maximum or $k$‑th maximum values in different applications \cite{subhash2021cooperative, subhash2022asymptotic,sagar2024rendezvous, sagar2026multi}. When the random variables are independent and identically distributed (i.i.d), this characterization is straightforward. However, when the variables are independent but not identically distributed (i.n.i.d), the process is more complicated. Recent literature has already used EVT for i.n.i.d. random variables to analyze metrics in energy-harvesting relay networks \cite{subhash2021cooperative}, choosing the $k$‑th best communication link under different fading conditions \cite{subhash2022asymptotic}, and selecting the best reconfigurable intelligent surfaces (RIS) in networks with multiple RISs  \cite{sagar2026multi} . 
% Because EVT gives a unified way to describe maximum or $k$‑th maximum events in complex selection problems, it makes sense to apply it to new areas too. 
One promising direction in FAS is using EVT to study spatial port diversity and multi-user scheduling.
% in FAS, which  open up exciting possibilities for future wireless designs. 
This motivates us to use EVT to find the $k$‑th order statistics of  Gumbel/GEV distributions and then analyze how FAS performs when multiple users are involved. This paper makes the following main contributions:
\begin{itemize}
    \item Modeling the channel distribution of FAS under the Gumbel domain, we derive closed-form expressions for the $k$-th order statistics over i.n.i.d.  Gumbel random variables using EVT.
    \item Since FAS channel behavior can also be described using the GEV distribution, we apply EVT to derive the $k$‑th order statistics for GEV random variables as well.
    \item We also derive performance measures such as outage probability and average throughput for both cases. All results are verified using Monte Carlo simulations.
\end{itemize}

\section{System Model }
Here, we consider a downlink multiuser SIMO 
system where a base station (BS) with a single antenna serves $M$ users, each equipped with a FAS. Each FA is connected to a single RF chain, with $N$ ports uniformly distributed along a line of length $W\lambda$, where $\lambda$ denotes the carrier wavelength and $W$ represents the antenna size. Similar to \cite{xu2026performance}, each FAS, model the fully correlated Rayleigh fading channel as
$\mathbf{h} = [h_{1}, h_{2}, \ldots, h_{N}]^{T} \in \mathbb{C}^{N \times 1}$, across the $N$ antenna ports. At each user, the FAS chooses the antenna port with the strongest channel envelope $(|h_{\text{FAS}}| = \max \{ |h_{1}|, |h_{2}|, \ldots, |h_{N}| \})$. In a point-to-point FAS system given in \cite{xu2026performance}, the authors fit the FAS channel distribution to a Gumbel model using maximum likelihood estimation as 
\begin{equation}
    \label{eq:gumb_cdf}
    F_{|h_{FAS}|}(z) = \exp\left(-\exp\left(-\frac{z - \mu}{\beta}\right)\right), \quad z \in \mathbb{R},
\end{equation}
where $\mu \in \mathbb{R}$ represents the location parameter and $\beta > 0$ represents the scale parameter. To achieve better fitting accuracy, the authors also, model the FAS channel distribution using the more flexible GEV distribution as 
\begin{equation}
    F_{|h_{FAS}|}^{gev}(z) = \exp \left( -\left[ 1 + \xi \left( \frac{z - \mu}{\sigma} \right) \right]^{-\frac{1}{\xi}} \right),
\end{equation}
with an additional shape parameter $\xi$.
\par We let $z_m$ represent the channel gain $(|h_{FAS}|)$ between the BS and user $ m$. The channel distribution can follow either a Gumbel or a GEV model. Since there are $M$ users, the BS always chooses the user with the strongest channel, meaning the one with the highest gain. Mathematically, the maximum channel gain is written as:
 \begin{equation}
      Z_{max}^M=\max_{m=1,\cdots, M} z _{m}.
  \end{equation}
In the next section, we use EVT to determine the distribution of this maximum/$k$-th maximum channel gain.

% Let $\{Z_{m}\}_{m=1}^{M}$ denote a sequence of $M$ independent, non-identically distributed ($i.n.i.d.$) Gumbel random variables. The cumulative distribution function (CDF) of $Z_m$ is given by
% \begin{equation}
%     \label{eq:gumbel_cdf}
%     F_{Z_m}(z) = \exp\left(-\exp\left(-\frac{z - \mu_m}{\beta_m}\right)\right), \quad z \in \mathbb{R},
% \end{equation}
% where $\mu_m \in \mathbb{R}$ represents the location parameter and $\beta_m > 0$ represents the scale parameter of the $m$-th RV.

% Suppose the pair of parameters $(\mu_m, \beta_m)$ takes values from a finite discrete set of $K$ distinct types:
% \begin{equation}
% \mathcal{S} = \{(\mu_1, \beta_1), (\mu_2, \beta_2), \dots, (\mu_K, \beta_K)\}.
% \end{equation}
% Let $M_i = \sum_{m=1}^M \mathbb{I}_{\{(\mu_m, \beta_m) = (\mu_i, \beta_i)\}}$ denote the multiplicity of the $i$-th group, such that $\sum_{i=1}^K M_i = M$.

% Let the ordered sequence be denoted by $Z_{(1:M)} \le Z_{(2:M)} \le \dots \le Z_{(M:M)}$. The $k$-th maximum order statistic is represented by $Z_{(M-k+1:M)}$. We define the normalized $k$-th maximum as
% \begin{equation}
% \tilde{Z}_{(M-k+1:M)} = \frac{Z_{(M-k+1:M)} - b_M}{a_M},
% \end{equation}
% where $a_M > 0$ and $b_M \in \mathbb{R}$ are the normalizing constants.

\section{Asymptotic Order Statistics}
Let $\{Z_{m}\}_{m=1}^{M}$ denote a sequence of $M$ i.n.i.d.  random variables. 
% The cumulative distribution function (CDF) of $Z_m$ is given by
% \begin{equation}
%     \label{eq:gumbel_cdf}
%     F_{Z_m}(z) = \exp\left(-\exp\left(-\frac{z - \mu_m}{\beta_m}\right)\right), \quad z \in \mathbb{R},
% \end{equation}
% where $\mu_m \in \mathbb{R}$ represents the location parameter and $\beta_m > 0$ represents the scale parameter of the $m$-th RV. 
Let the ordered sequence be denoted by $Z_{(1:M)} \le Z_{(2:M)} \le \dots \le Z_{(M:M)}$. The $k$-th maximum order statistic is represented by $Z_{(M-k+1:M)}$. We define the normalized $k$-th maximum as
\begin{equation}
    \tilde{Z}_{(M-k+1:M)} = \frac{Z_{(M-k+1:M)} - b_M}{a_M},
\end{equation}
where $a_M > 0$ and $b_M \in \mathbb{R}$ are the normalizing constants. We use the following Lemma from EVT to obtain the distribution of the $k$-th maximum order statistic when the RVs follow either a Gumbel or a GEV cumulative distribution function (CDF).
\begin{lemma} \label{thm_order_stat} \color{black}
    Assume that for suitable normalizing constants $a_{M}>0,$ $b_{M}$
    \begin{equation}
        \delta_{M}=\max _{1 \leq m \leq M} 1-F_{z_n} \left(a_M z +b_M\right) \rightarrow 0 \text { as } M \rightarrow \infty.
        \label{ua1}
    \end{equation}
    Then $\tilde{\phi}_{M-k+1:M}(z) = \mathbb{P}\left(\frac{Z_{(M-k+1:M)}-b_M}{a_M} \leq z \right)$ converges weakly to a non degenerate distribution function $\tilde{\phi}_{M-k+1}\left(z \right)$ if and only if, for all $z$ for which $\tilde{\phi}_{M-k+1}\left(z \right)>0$, the limit
    \begin{equation}
        \tilde{u}(z) = \lim _{M \rightarrow \infty} \sum_{m=1}^{M} 1-F_{Z_n}(a_M z+b_M) \ \text{is finite,}
        \label{ua2}
    \end{equation}
    and the function
    \begin{equation}
        \tilde{\phi}_{k}\left(\gamma \right) = \sum\limits_{m=0}^{k-1} \frac{\tilde{u}^m(z)}{m!} \exp (-\tilde{u}(z)), 
        \label{ua-3}
    \end{equation}
    is a non degenerate distribution. 
    % The actual limit of $\tilde{\gamma}_{(N-k+1:N)}=\frac{\gamma_{(N-k+1: N)}-b_{N}}{a_{N}} $ is the one given in (\ref{ua-3}). 
    \end{lemma}
    	
    \begin{proof}
    Please refer \cite{barakat2002limit} for the detailed proof.
    \end{proof}     
% \begin{lemma}[Barakat, 2002]
% \label{lemma:barakat}
% Assume that for suitable normalizing sequences $a_M > 0$ and $b_M \in \mathbb{R}$, the asymptotic uniformity condition holds:
% \begin{equation}
% \delta_M = \max_{1 \le m \le M} \left[1 - F_{Z_m}(a_M z + b_M)\right] \to 0 \quad \text{as } M \to \infty.
% \end{equation}
% Then, the normalized distribution function $\tilde{\phi}_{k:M}(z) = \mathbb{P}\left(\frac{Z_{(M-k+1:M)} - b_M}{a_M} \le z\right)$ converges weakly to a non-degenerate distribution $\tilde{\phi}_k(z)$ as $M \to \infty$ if and only if
% \begin{equation}
% \label{eq:u_tilde_def}
% \tilde{u}(z) = \lim_{M \to \infty} \sum_{m=1}^{M} \left[1 - F_{Z_m}(a_M z + b_M)\right] < \infty,
% \end{equation}
% and the limiting CDF is given by
% \begin{equation}
% \tilde{\phi}_k(z) = \sum_{m=0}^{k-1} \frac{\tilde{u}^m(z)}{m!} \exp(-\tilde{u}(z)) = \frac{\Gamma(k, \tilde{u}(z))}{\Gamma(k)},
% \end{equation}
% where $\Gamma(k, x) = \int_x^\infty t^{k-1}e^{-t}dt$ is the upper incomplete Gamma function and $\Gamma(k) = \Gamma(k, 0)$.
% \end{lemma}
\subsection{$k$-th order statistics with Gumbel distribution}
Assuming the FAS channel follows a Gumbel distribution, we apply Lemma \ref{thm_order_stat}  to derive the expression for the $k$-th order statistic of i.n.i.d Gumbel RVs. This result is presented in the following theorem.
\begin{theorem}
\label{thm:main_gumbel}
The asymptotic CDF of the normalized $k$-th maximum $\tilde{Z}_{(M-k+1:M)}$ of a sequence of $M$ $i.n.i.d.$ Gumbel random variables as $M \to \infty$ is given by
\begin{equation}
    \label{eq:finalG_cdf}
        F_{\tilde{Z}_{(M-k+1:M)}}(z) = \frac{\Gamma(k,  \exp(-z))}{\Gamma(k)},
\end{equation}
for the choice of normalizing constants $a_M = \tilde{\beta}
$, and $b_M = \tilde{\beta}(\log(\tilde{M})+c)$
with $c=\frac{\tilde{\mu}}{\tilde{\theta}\tilde{\beta}}$. 
Here, $M$ i.n.i.d. RVs, each associated with a parameter pair $(\mu_i,\beta_i)$ drawn from a finite set. 
The pair $(\mu_i,\beta_i)$ occurs $M_i$ times within this collection. Let $\tilde{\beta} = \max_{1 \leq i \leq P} \{ \beta_i \},$ and let $\tilde{\mu}$ be the parameter associated with this largest value.. 
The pair $(\tilde{\mu},\tilde{\beta})$ occurs $\tilde{M}$ times, and $\tilde{M} \to \infty$ as $M \to \infty$.

% Here, $\tilde{\beta} = \max_{1 \le i \le K} \{\beta_i\}$, $\mathcal{I}_{\max} = \{i : \beta_i = \tilde{\beta}\}$, and $\tilde{\mu}$ is chosen as the dominant location parameter in $\mathcal{I}_{\max}$ such that
% \begin{equation}
% \lim_{M \to \infty} \frac{M_i}{\tilde{M}} \exp\left(\frac{\mu_i - \tilde{\mu}}{\tilde{\beta}}\right) < \infty, \quad \forall i \in \mathcal{I}_{\max},
% \end{equation}
% with $\tilde{M} = \sum_{m=1}^M \mathbb{I}_{\{\beta_m = \tilde{\beta},\, \mu_m = \tilde{\mu}\}}$.
\end{theorem}

\begin{proof}
For large values of $b_M$, as $M \to \infty$, the survival function of each individual Gumbel variable can be expanded using the Taylor series expansion $1 - e^{-x} \approx x$:
\begin{align}\label{tay}
1 - F_{Z_m}(a_M z + b_M) &= 1 - \exp\left(-\exp\left(-\frac{a_M z + b_M - \mu_m}{\beta_m}\right)\right) \nonumber \\
&\approx \exp\left(-\frac{a_M z + b_M - \mu_m}{\beta_m}\right).
\end{align}
Substituting this expansion into Eq. (\ref{ua2}):
\begin{equation}
    \tilde{u}(z) = \lim_{M \to \infty} \sum_{i=1}^P M_i \exp\left(-\frac{a_M z + b_M - \mu_i}{\beta_i}\right).
\end{equation}
Each of the $M$ i.n.i.d. RVs is associated with a parameter pair $(\mu_i,\beta_i)$ from a finite set, with $(\mu_i,\beta_i)$ occurring $M_i$ times. From Theorem \ref{thm:main_gumbel}, $ \tilde{\beta}=\max_{1\le i\le P}\{\beta_i\}, $ and let $\tilde{\mu}$ be the corresponding parameter, occurring $\tilde{M}$ times.

Let $a_M = \tilde{\beta}$, and $b_M =a_M c_M=\tilde{\beta}(\log(\tilde{M})+c)$ be the normalizing constants with $c$ as a constant. So, 
\begin{equation}
    \tilde{u}(z) = \lim_{M \to \infty} \sum_{i=1}^P M_i \exp\left(-\frac{\tilde{\beta} z + \tilde{\beta}(\log(\tilde{M})+c)  - \mu_i}{\beta_i}\right).
\end{equation}
\begin{align}
    \tilde{u}(z) = &\lim_{M \to \infty} \sum_{i=1}^P M_i \exp\left(-\frac{\tilde{\beta} z }{\beta_i}\right)\exp\left(-\frac{ \tilde{\beta}(\log(\tilde{M})) }{\beta_i}\right)\\ \nonumber &\exp\left(-\frac{ \tilde{\beta}c  }{\beta_i}+\frac{  \mu_i}{\beta_i}\right).
\end{align}
Let $\theta_i=\frac{\tilde{\beta}}{\beta_i}$, and $\tilde{\theta}=\min \{\theta_i\}$. Then,
\begin{equation}
    \tilde{u}(z) = \lim_{M \to \infty} \sum_{i=1}^P  \exp\left(-\theta_i z \right) \frac{M_i}{\tilde{M}^{\theta_i}}\exp\left(-\theta_i c+\frac{  \mu_i}{\beta_i}\right).
\end{equation}
Substituting $c=\frac{\tilde{\mu}}{\tilde{\theta}\tilde{\beta}}$, we get 
\begin{align}\label{meq}
    \tilde{u}(z) & = \lim_{M \to \infty} \sum_{i=1}^P  \exp\left(-\theta_i z \right) \frac{M_i}{\tilde{M}^{\theta_i}}\exp\left(- \frac{\theta_i\tilde{\mu}}{\tilde{\theta}\tilde{\beta}}+\frac{  \mu_i}{\beta_i}\right)\\ \nonumber
    &=\lim_{M \to \infty} \sum_{i=1}^P  \exp\left(-\theta_i z \right) p_i.
\end{align}
Consider the case where $\beta_i = \tilde{\beta}$. In this setting, we obtain  $\tilde{\mu} = \mu_i$, $\tilde{M} = M_i$, and $\theta_i = 1$. Substituting these values into Eq. (\ref{meq}), the expression reduces to  $\exp(-z)$.

Next, for any index $i$ such that $\beta_i < \tilde{\beta}$, we observe that
$\lim_{M \to \infty} \frac{M_i}{\tilde{M}^{\theta_i}} = 0$,
since $\theta_i = \frac{\tilde{\beta}}{\beta_i} > 1$ and $\tilde{M} \to \infty$ as $M \to \infty$.
Combining both cases, substitution into Eq. (\ref{meq}) yields  $\tilde{u}(z) = \exp(-z)$.
Because $\tilde{u}(z)$ is finite and the function $-\tilde{u}(z) = -\exp(-z)$ is concave, 
substituting $\tilde{u}(z)$ into Eq. (\ref{ua-3}) of Lemma \ref{thm_order_stat} establishes the desired result and completes the proof.
\end{proof}
\subsection{$k$-th order statistics with GEV distribution}
Since the FAS channel can also be modeled using a GEV distribution, we apply Lemma \ref{thm_order_stat} to derive the$ k$-th order statistic for i.n.i.d GEV RVs. This result is presented in the following theorem.
\begin{theorem}
\label{thm:main_gev}
The asymptotic CDF of the normalized $k$-th maximum $\tilde{Z}_{(M-k+1:M)}$ of a sequence of $M$ $i.n.i.d.$ GEV RVs as $M \to \infty$ is given by
\begin{equation}
    \label{eq:final_cdf}
        F_{\tilde{Z}_{(M-k+1:M)}}(z) = \frac{\Gamma(k,  (1 + z)^{-\frac{1}{\tilde{\xi}}})}{\Gamma(k)},
\end{equation}
for the choice of normalizing constants $a_M = \frac{\tilde{\sigma}}{\tilde{\xi}} \tilde{M}^{\tilde{\xi}}
$, and $b_M = a_M + c$
with $c=\tilde{\mu} - \frac{\tilde{\sigma}}{\tilde{\xi}}$. 
Here, $M$ i.n.i.d. RVs, each associated with a parameter triplet $(\mu_i,\sigma_i, \xi_i)$ drawn from a finite set. 
The triplet $(\mu_i,\sigma_i, \xi_i)$ occurs $M_i$ times within this collection. Let $\tilde{\xi} = \max_{i} \{\xi_i\}$, and let $(\tilde{\mu}, \tilde{\sigma}) $ be the parameters associated with this largest value.. 
The triplet $(\mu_i,\sigma_i, \xi_i)$ occurs $\tilde{M}$ times, and $\tilde{M} \to \infty$ as $M \to \infty$.
\end{theorem}

\begin{proof}
Let $Z_m$ follow a GEV distribution with parameters $(\mu_m, \sigma_m, \xi_m)$ and CDF given by
\begin{equation}
    F_{Z_m}(z) = \exp \left( -\left[ 1 + \xi_m \left( \frac{z - \mu_m}{\sigma_m} \right) \right]^{-\frac{1}{\xi_m}} \right).
\end{equation}

Again, from Lemma \ref{thm_order_stat} we need to prove, 
\begin{equation}
\tilde{u}(z)_{gev} = \lim_{M \to \infty} \sum_{m=1}^{M} \left( 1 - F_{Z_m}(a_M z + b_M) \right) < \infty.
\end{equation}

Similar to Eq. (\ref{tay}), using the first-order Taylor series expansion $\exp(-y) \approx 1 - y$ as $y \to 0$
\begin{equation}
    1 - F_{Z_m}(a_M z + b_M) \simeq \left[ 1 + \xi_m \left( \frac{a_M z + b_M - \mu_m}{\sigma_m} \right) \right]^{-\frac{1}{\xi_m}}.
\end{equation}

Thus, the limiting sum becomes
\begin{equation}
    \tilde{u}(z)_{gev} = \lim_{M \to \infty} \sum_{m=1}^{M} \left[ 1 + \xi_m \left( \frac{a_M z + b_M - \mu_m}{\sigma_m} \right) \right]^{-\frac{1}{\xi_m}}.
\end{equation}

Consider a set of $P$ distinct parameter triplets $\{(\mu_i, \sigma_i, \xi_i)\}_{i=1}^{P}$, where $ M_i = \sum_{m=1}^{M} \mathbb{I}_{(\mu_m = \mu_i,\, \sigma_m = \sigma_i,\, \xi_m = \xi_i)}$ with $\sum_{i=1}^{K} M_i = M.$ In addition, let $\tilde{\xi} = \max_{i} \{\xi_i\}$ be the dominant shape parameter, and let $\tilde{\mu}$ and $\tilde{\sigma}$ be its associated parameters, which appear $\tilde{M}$ times.

The sum is then grouped as
\begin{align}
    \tilde{u}(z)_{gev} &= \lim_{M \to \infty} \sum_{i=1}^{P} M_i \left[ 1 + \xi_i \left( \frac{a_M z + b_M - \mu_i}{\sigma_i} \right) \right]^{-\frac{1}{\xi_i}} \\
    &= \lim_{M \to \infty} \sum_{i=1}^{P} M_i \left[ 1 + \frac{\xi_i}{\sigma_i} a_M z + \frac{\xi_i}{\sigma_i} b_M - \frac{\xi_i}{\sigma_i} \mu_i \right]^{-\frac{1}{\xi_i}}.
\end{align}

Let the normalizing parameters be defined as $a_M = \frac{\tilde{\sigma}}{\tilde{\xi}} \tilde{M}^{\tilde{\xi}}$, and $b_M = a_M + c$ with $c$ as a constant.
\begin{equation}
   = \lim_{M \to \infty} \sum_{i=1}^{P} M_i \left[ 1 + \frac{\xi_i}{\sigma_i} \frac{\tilde{\sigma}}{\tilde{\xi}} \tilde{M}^{\tilde{\xi}} \cdot z + \frac{\xi_i}{\sigma_i} \cdot \frac{\tilde{\sigma}}{\tilde{\xi}} \tilde{M}^{\tilde{\xi}} + \frac{\xi_i}{\sigma_i} c - \frac{\xi_i}{\sigma_i} \mu_i \right]^{-\frac{1}{\xi_i}}
\end{equation}
\begin{equation}
    = \lim_{M \to \infty} \sum_{i=1}^{P} M_i \left[ \frac{\xi_i}{\tilde{\xi}} \frac{\tilde{\sigma}}{\sigma_i} \tilde{M}^{\tilde{\xi}} \left( \frac{\tilde{\xi}}{\xi_i} \frac{\sigma_i}{\tilde{\sigma}} \frac{1}{\tilde{M}^{\tilde{\xi}}} + z + 1 + \frac{\tilde{\xi}}{\tilde{\sigma}} \frac{c}{\tilde{M}^{\tilde{\xi}}} - \frac{\tilde{\xi}}{\tilde{\sigma}} \frac{1}{\tilde{M}^{\tilde{\xi}}} \mu_i \right) \right]^{-\frac{1}{\xi_i}}
\end{equation}
\begin{equation}\label{eq22}
    \begin{aligned}
    = \lim_{M \to \infty} \sum_{i=1}^{P} &\frac{M_i}{\tilde{M}^{\frac{\tilde{\xi}}{\xi_i}}} \left( \frac{\xi_i}{\tilde{\xi}} \frac{\tilde{\sigma}}{\sigma_i} \right)^{-\frac{1}{\xi_i}} \\
    &\times \left[ 1 + z + \frac{\tilde{\xi}}{\tilde{\sigma}} \frac{1}{\tilde{M}^{\tilde{\xi}}} \left( \frac{\sigma_i}{\xi_i} + c - \mu_i \right) \right]^{-\frac{1}{\xi_i}}
    \end{aligned}
\end{equation}
% \begin{equation}
% a_M = \frac{\tilde{\sigma}}{\tilde{\xi}} M^{\tilde{\xi}}, \qquad b_M = a_M + C.
% \end{equation}

% To eliminate the interior leading offset:
% \begin{equation}
% \frac{\tilde{\xi}}{\tilde{\sigma}} \frac{1}{M^{\tilde{\xi}}} \left( \frac{\sigma_i}{\xi_i} + C - \mu_i \right) \to 0,
% \end{equation}
Let $c = \tilde{\mu} - \frac{\tilde{\sigma}}{\tilde{\xi}}$, and substituting $c$ in $b_M$ leads to $b_M= \tilde{\mu} + \frac{\tilde{\sigma} (M^{\tilde{\xi}} - 1)}{\tilde{\xi}}.$
Further, substituting $c$ in Eq. (\ref{eq22}) yields
\begin{align}\label{eq23}
    \tilde{u}(z)_{gev} &= \lim_{M \to \infty} \sum_{i=1}^{P} \frac{M_i}{\tilde{M}^{\frac{\tilde{\xi}}{\xi_i}}} \left( \frac{\xi_i}{\tilde{\xi}} \frac{\tilde{\sigma}}{\sigma_i} \right)^{-\frac{1}{\xi_i}} \nonumber \\
    &\quad \times \left[ 1 + z + \frac{\tilde{\xi}}{\tilde{\sigma}} \frac{\left( \frac{\sigma_i}{\xi_i} - \frac{\tilde{\sigma}}{\tilde{\xi}} \right) + (\tilde{\mu} - \mu_i)}{\tilde{M}^{\tilde{\xi}}} \right]^{-\frac{1}{\xi_i}}.
\end{align}

For a dominant component where $\tilde{\mu} = \mu_i$, $\tilde{\sigma} = \sigma_i$, $\tilde{\xi} = \xi_i$, and $\tilde{M}=M_i$, then $\tilde{u}(z)_{gev} = (1 + z)^{-\frac{1}{\tilde{\xi}}}.$ For all other indices where  $\frac{\tilde{\xi}}{\xi_i} > 1$, then $\lim_{M \to \infty} \frac{M_i}{\tilde{M}^{\frac{\tilde{\xi}}{\xi_i}}} \to 0$. Consequently, their contributions vanish asymptotically in the limit. Putting both cases together and substituting into Eq.~(\ref{eq23}) gives $\tilde{u}(z)_{gev} = (1 + z)^{-\frac{1}{\tilde{\xi}}}.$
Because $\tilde{u}(z)_{gev}$ is finite and the function $-\tilde{u}(z)_{gev} = -(1 + z)^{-\frac{1}{\tilde{\xi}}}$ is concave, using $\tilde{u}(z)_{gev}$ in Eq. (\ref{ua-3}) of Lemma \ref{thm_order_stat} satisfies the required condition and completes the proof. This also demonstrates that the use of EVT leads to a much simpler limiting distribution for the asymptotic CDF of the normalized maximum of GEV RVs, whereas deriving the same result without EVT involves a considerably more complicated expression.
\end{proof}
The unnormalized statistics can be obtained by substituting $z$ by $\frac{z-b_M}{a_M}$ in Eq. (\ref{eq:finalG_cdf}), and Eq. (\ref{eq:final_cdf}) . Therefore, $F_{Z_{(M-k+1:M)}}(z)$ can be written as
  \begin{equation}
     F_{Z_{(M-k+1:M)}}(z)=F_{\tilde{Z}_{(M-k+1:M)}}(z)|_{z =\frac{z -b_M}{a_M}}.
  \end{equation}
\subsection{Outage Probability and Average Throughput}
The asymptotic outage probability for the $k$-th order statistic, evaluated at a threshold $z_{th}$, can be expressed as follows
\begin{align}
     P_{out}= & \mathbb{P}\left ( \gamma _{a} Z_{(M-k+1:M)}\leq z_{th}\right )=F_{Z_{(M-k+1:M)}}\left ( \frac{z_{th}}{\gamma _{a}} \right )\nonumber \\ &=\frac{\Gamma \left ( k, \tilde{u}(\frac{\frac{z_{th}}{\gamma_a} -b_{M}}{a_{M}})\right )}{\Gamma \left ( k \right )}.
\end{align}
Given the CDF of the k-th maximum, $Z_{(M-k+1:M)}$, for i.n.i.d RVs, we can use it to derive the average throughput as 
\begin{equation}\label{er_1}
    C_{M-k+1:M}=\mathbb{E}\left [\log_2\left ( 1+\gamma_a Z_{(M-k+1:M)} \right )  \right ].
\end{equation}
The expression in (\ref{er_1}) can be solved using the following numerical integration.
\begin{equation}\label{er_2}
    C_{M-k+1:M}=\int_{0}^{\infty }\log_2\left ( 1+\gamma_a Z_{(M-k+1:M)} \right )f_{Z_{(M-k+1:M)}}\left ( z  \right )dz.
\end{equation}
Here, $f_{Z_{(M-k+1:M)}}\left ( z  \right )$ is the PDF of $k$-th maximum  i.e. $Z_{(M-k+1:M)}$.
\section{Simulation Results}
In the simulations, we consider a BS equipped with a single
transmit antenna serving $M$ users, each equipped with a FAS receiver. The BS selects the user with the best channel realization for communication. We model the channel distribution between the BS and each FAS receiver using either the Gumbel or GEV distribution. Similar to \cite{xu2026performance}, the parameters of these distributions are determined by the system parameters $(N,W)$ according to the expressions given in \cite[Eqs. (20), (21), (29), (30), (31)]{xu2026performance}.
\begin{figure}[h]
    \centering
    \includegraphics[scale=0.5]{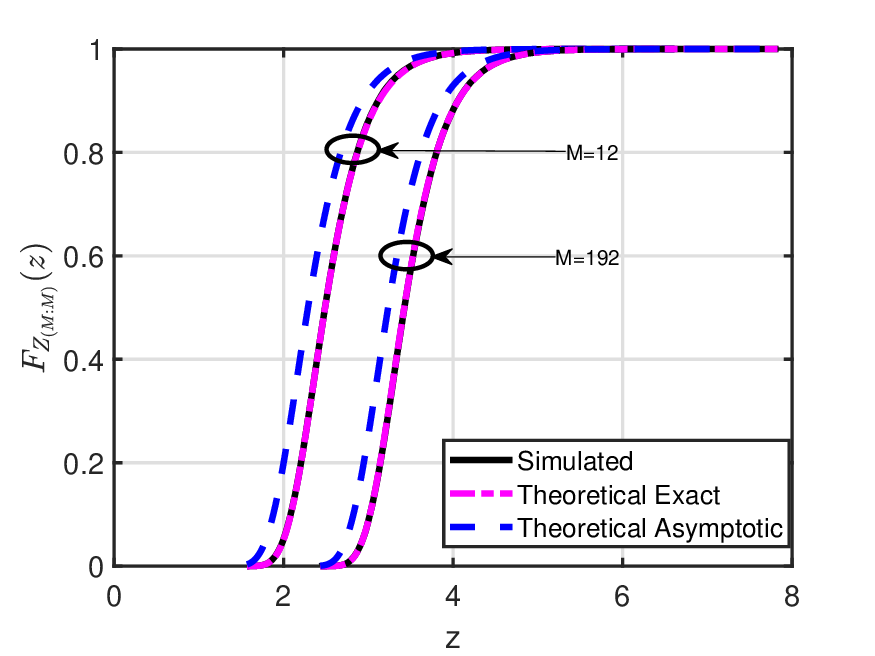}
    \caption{CDF of $Z_{(M:M)}$ for i.n.i.d. with $M=12$ and $M=192$ }
    \label{fig:inid_1}
\end{figure}
We consider $M$ i.n.i.d. RVs, and these RVs are divided into $P$ groups, where the $i$-th
group contains $M_i$ RVs, such that $ \sum_{i=1}^{P} M_i = M.$ For the Gumbel distribution, each group is characterized by the parameters $(\mu_i,\beta_i)$, while for the GEV distribution, the parameters are $(\mu_i,\sigma_i,\xi_i)$, where
$i\in\{1,\ldots,P\}$. We  compare the theoretical and empirical
CDFs of the $k$-th largest order statistic to verify the theoretical
results.
\begin{figure}[h]
    \centering
    \includegraphics[scale=0.5]{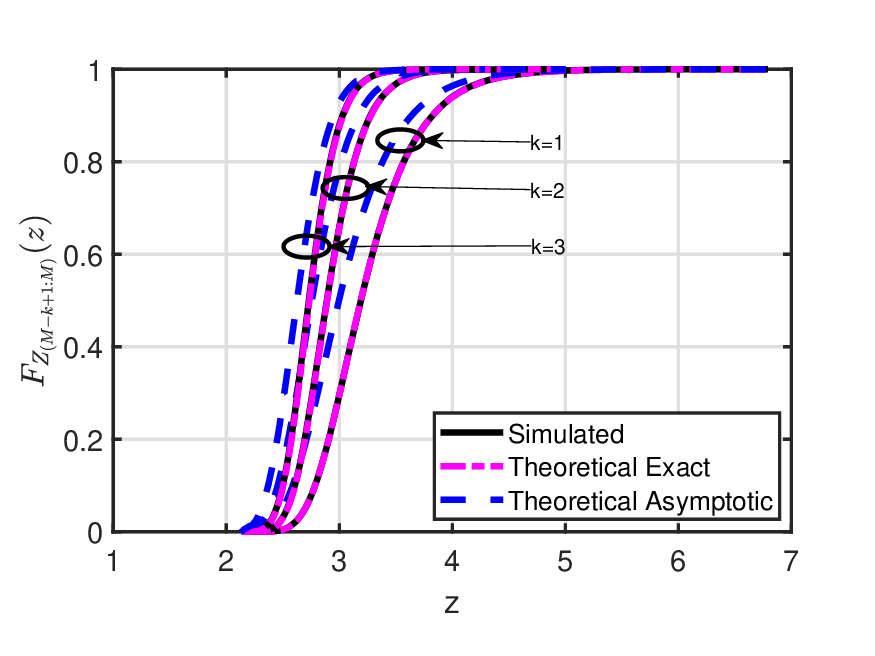}
    \caption{CDF of $Z_{(M-k+1:M)}$ for i.n.i.d. with k=1,2, and 3}
    \label{fig:inid_2}
\end{figure}
In Fig. \ref{fig:inid_1}, we show the CDFs of the maximum order
statistics for the Gumbel distribution with $M=12$ and $M=192$.
We consider three sets of system parameters:
$(N_1,W_1)=(30,3)$, $(N_2,W_2)=(20,3)$, and
$(N_3,W_3)=(10,3)$. The number of RVs in the three groups are
$M_1=M/2$, $M_2=M/4$, and $M_3=M/4$, respectively.
Fig. \ref{fig:inid_2},  further extends the analysis by presenting the CDFs of
the $k$-th largest order statistics for $k=1,2,$ and $3$. In both Figs. \ref{fig:inid_1} and \ref{fig:inid_2}, the theoretical and simulated results show good agreement, which improves as the number of RVs ($M$) increases. Even for small $M$, the theoretical results closely match the simulations.
\begin{figure}[h]
    \centering
    \includegraphics[scale=0.5]{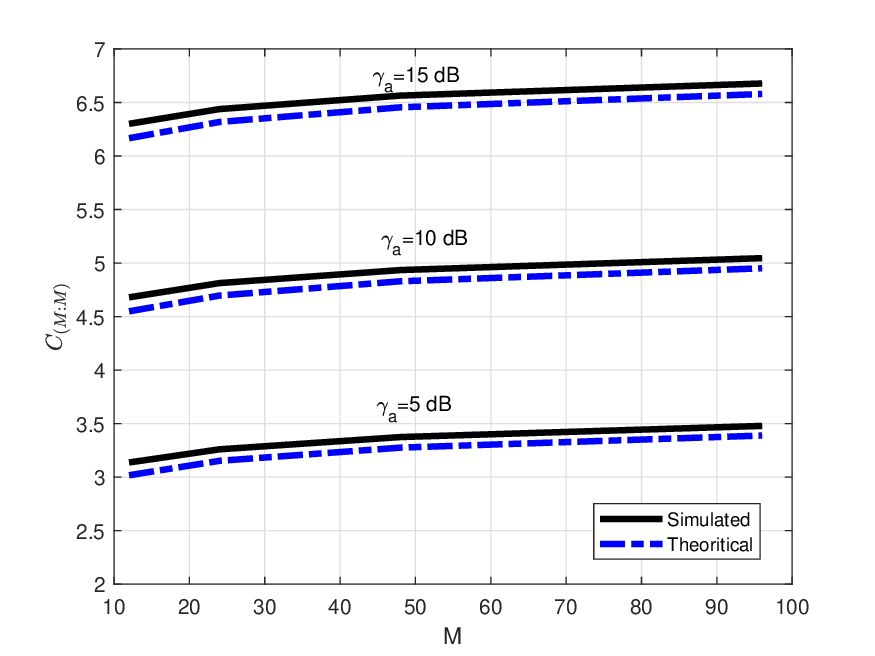}
    \caption{ Average throughput for different values of $M$ }
    \label{fig:inid_5}
\end{figure}
Fig. \ref{fig:inid_5} shows the average throughput for the Gumbel distribution with different values of $\gamma_a$. We observe that the theoretical results agree well with the simulation results.
\par
\begin{figure}[h]
    \centering
    \includegraphics[scale=0.5]{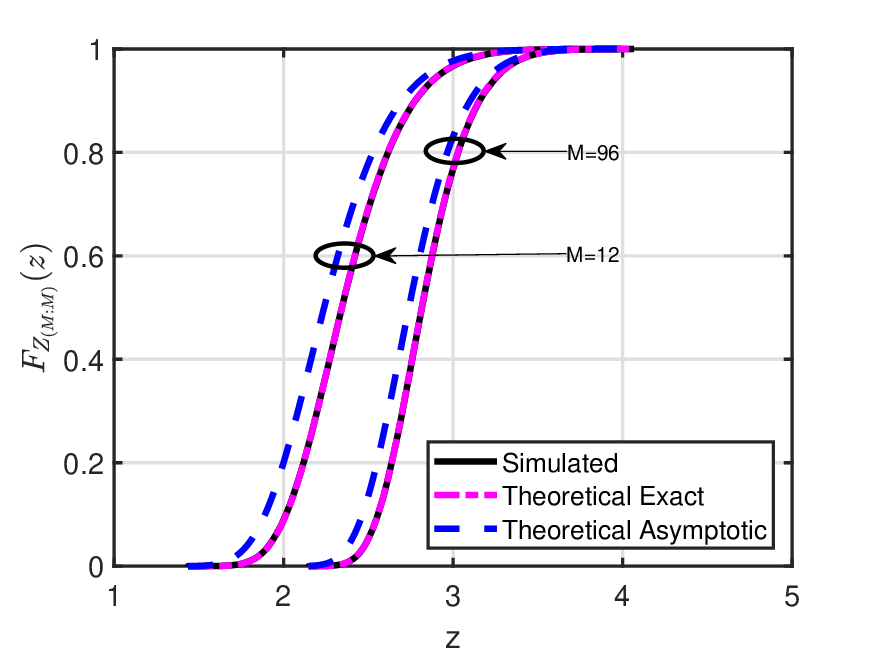}
    \caption{CDF of $Z_{(M:M)}$ for i.n.i.d. with $M=12$ and $M=192$ }
    \label{fig:inid_3}
\end{figure}

\begin{figure}[h]
    \centering
    \includegraphics[scale=0.5]{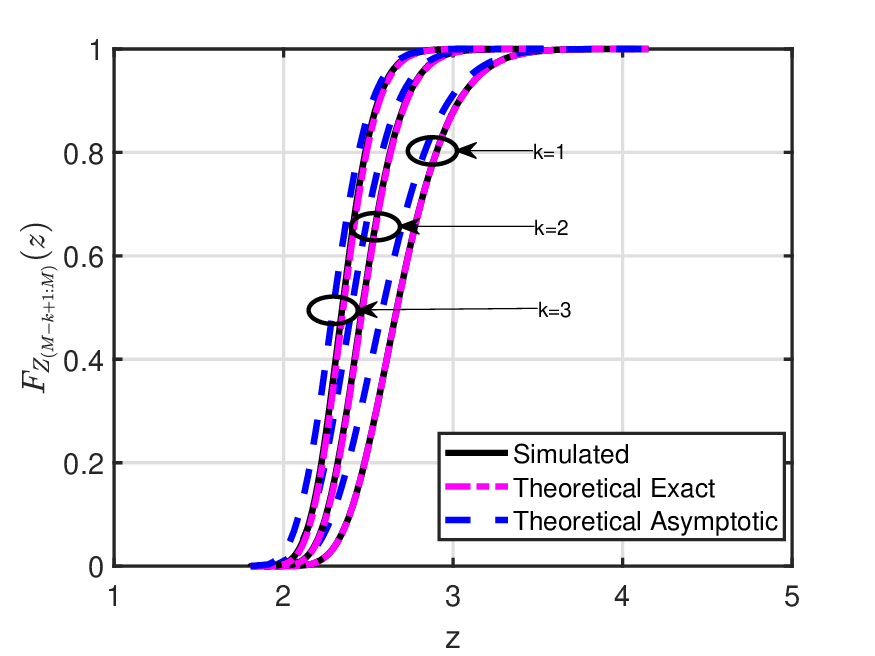}
    \caption{CDF of $Z_{(M-k+1:M)}$ for i.n.i.d. with k=1,2, and 3}
    \label{fig:inid_4}
\end{figure}

\begin{figure}[h]
    \centering
    \includegraphics[scale=0.5]{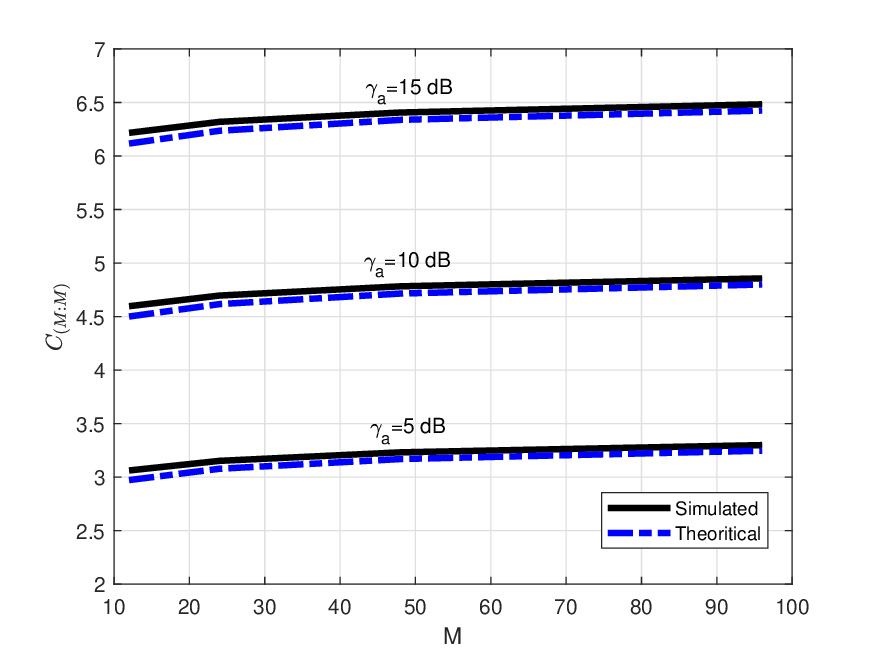}
    \caption{Average throughput for different values of $M$ }
    \label{fig:inid_6}
\end{figure}

 Next, we present the results for GEV distribution. Fig. \ref{fig:inid_3}
illustrates the CDFs of the maximum order statistics for $M=12$
and $M=192$, using three sets of system parameters:
$(N_1,W_1)=(30,3)$, $(N_2,W_2)=(20,2)$, and
$(N_3,W_3)=(10,1)$. The corresponding numbers of RVs are
$M_1=M/2$, $M_2=M/4$, and $M_3=M/4$, respectively.
Furthermore, Fig. \ref{fig:inid_4} shows the CDFs of the
$k$-th largest order statistics for $k=1,2,$ and $3$. The plots in Figs. \ref{fig:inid_3} and \ref{fig:inid_4} demonstrate a close match between the analytical predictions and simulation results, even for small values of $M$. The agreement further improves as $M$ increases.
Fig. \ref{fig:inid_6} compares the average throughput for different values of $\gamma_a$ under the GEV distribution. The close agreement between the theoretical and simulated curves validates the derived analytical expressions.
Similar to the findings in \cite{xu2026performance}, the GEV distribution yields a closer match to the simulated results than the Gumbel distribution, demonstrating its improved accuracy in characterizing the system performance.
\section{{Conclusions }}
In this paper, we studied FAS channel performance using Gumbel and GEV distributions. Using EVT, we derived the asymptotic distributions of the $k$-th largest order statistics for i.n.i.d. random variables. We also derived expressions for the outage probability and average throughput. Monte Carlo simulations were used to verify the theoretical results, and the results showed good agreement with the analytical expressions. We also observed that the GEV distribution provides better performance characterization than the Gumbel distribution under the considered system settings. Overall, this work provides a useful approach for analyzing FAS performance under different channel distribution models.

\bibliographystyle{IEEEtran}
	\bibliography{reference}
\end{document}